\documentclass[aps,prb,groupedaddress]{revtex4-2}

\usepackage {amssymb}
\usepackage {amsmath}
\usepackage{graphicx}

\begin{document}


\title{Green's functions for semi-infinite narrow achiral $(2m,m)$ nanoribbons} 



\author{Lyuba Malysheva}
\email[]{malysh@bitp.kyiv.ua}
\affiliation{Bogolyubov Institute for Theoretical Physics, Kyiv, Ukraine}


\date{\today}

\begin{abstract}

Based on the Su-Schrieffer-Heeger-H\"uckel-type Hamiltonian, exact analytical expressions are  derived for the Green's functions of semi-infinite chains of naphthalene and pyrene molecules, treated as narrow $(2m, m)$-type graphene nanoribbons. These relations can be used to determine transmission coefficients in structures of the "molecular wire - molecule (or molecular system) -molecular wire" type, where narrow $(2m, m)$ graphene nanoribbons serve as the molecular wires. Corresponding analytical expressions for the Green's functions of infinite naphthalene and pyrene oligomers are also presented.

 \end{abstract} 


\maketitle 

\section{Introduction}

 The rapid development of molecular electronics - a field in which molecules and molecular systems are treated as functional elements of electronic circuits - has facilitated the creation of various "wire-molecular system-wire" structures. Such systems enable experimental measurements of the electric current flowing through individual molecules, nanoribbons, nanotubes, self-assembled monolayers, and nanometer-scale dielectric or semiconductor films.
Interpreting these experiments, typically based on the Landauer theory of conduction, generally requires computer modeling of the electronic and transport properties of the molecules involved. Since such studies often yield limited information, contingent upon the specific method employed, there is a growing need to develop analytical approaches for investigating the fundamental characteristics of molecular junctions.

\begin{figure}[t!]
\centering
\includegraphics[width=0.8\textwidth]{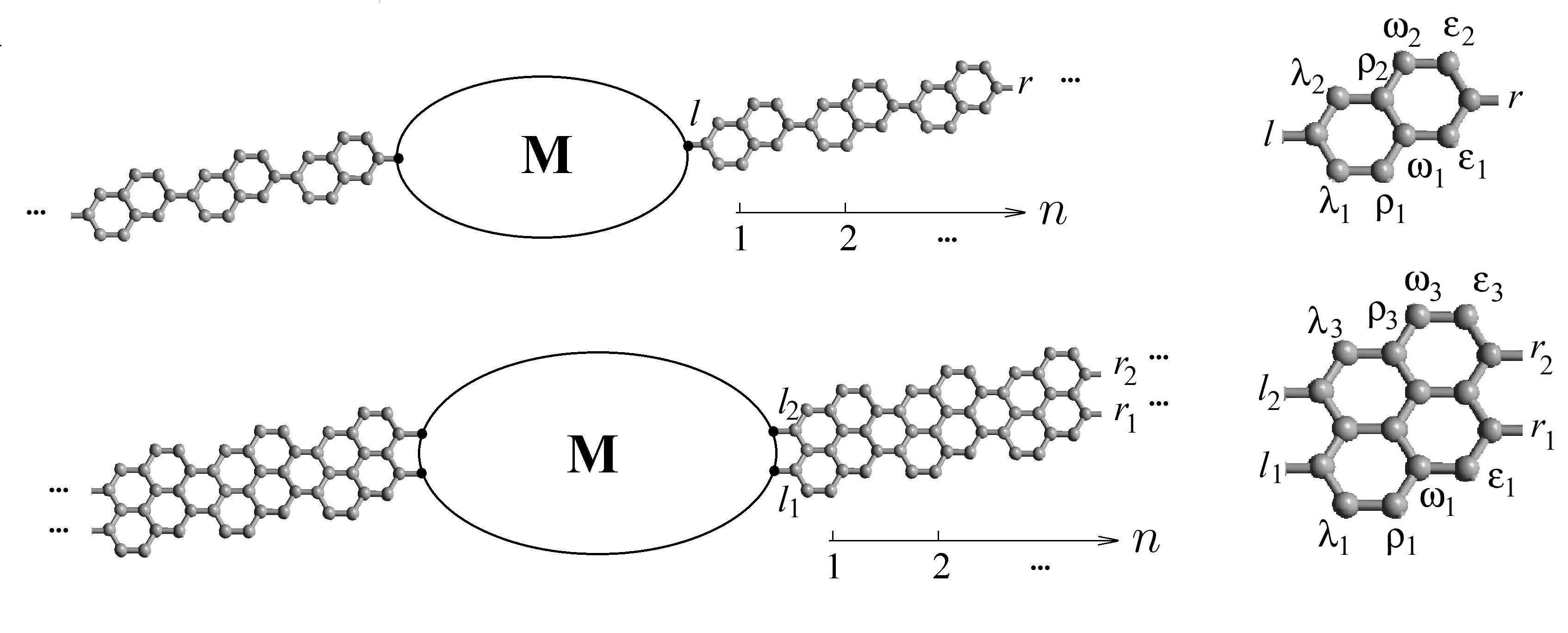}
\caption{Schematic representation of a "molecular wire - molecular system (M) - molecular wire" system,
in which polynaphthalene (top panel) and polypyrene (bottom panel) serve as the molecular wires.
The panels on the right show the numbering of carbon atoms in the naphthalene and pyrene molecules: the naphthalene monomer contains 10 atoms: $\alpha =l, \lambda_{1,2}$, $\rho_{1,2}$, $\omega_{1,2}$,
 $\varepsilon_{1,2}$ and $r$, while the pyrene molecule has 16 carbon atoms denoted by $\alpha=l_{1,2}, \lambda_{1,2,3}$, $\rho_{1,2,3}$, $\omega_{1,2,3}$,
 $\varepsilon_{1,2,3}$ and $r_{1,2}$. The semiinfinite sequences of monomers are numbered by $n=1,2,\dots$.}\label{Fig1}
\end{figure}

Theoretical research into molecular systems of this type \cite{Aviram,Datta,Nitzan,Ratner,NitzRat2019} is primarily based on the Landauer-B\"uttiker theory \cite{Landauer,But}, which describes the conductance of molecular junctions. A key parameter in this theory is the transmission coefficient $T(E)$ - the probability that electrons leaving the left-hand wire will pass through the junction region and enter the right-hand wire - which is typically determined using the "trace formula" proposed by Datta \cite{Datta}. In the present work, we focus on the description of molecular wires, specifically, narrow graphene nanoribbons, connected to an individual molecule or a molecular system (M), as shown in Fig.~\ref{Fig1}.  More precisely, we consider a semi-infinite chain of naphthalene or pyrene molecules (isolated naphthalene and pyrene molecules are shown in the right panel of Fig.~\ref{Fig1}) as molecular wires, with the molecules connected to one another by one or two covalent C--C bonds. It is assumed that all free valences along the edges of the nanoribbons are saturated with hydrogen atoms (not shown in the figure), making the model under consideration an ideal $\pi$-electron system. Consequently, the electronic properties can be adequately described by the H\"uckel-type Hamiltonian, which depends on a single parameter, the C-C hopping integral, equal to $-\beta$ ($\beta>0$) for nearest-neighbor carbon atoms. In what follows, this parameter is used as the unit of energy, and the Fermi energy of the $\pi$-electrons is taken as the reference point.  Semi-infinite polynaphthalene and polypyrene are hereinafter abbreviated as PN and PP, respectively.   The goal of this study is to derive analytical expressions for the Green's functions of PN and PP that appear in the relation for the transmission coefficient, which is briefly discussed in the next section.
 
   \section{Transmission Coefficient}\label{Sec2}
   
We consider two molecular wires connected to a scattering region,  in other words, as shown in Fig.~\ref{Fig1}, there is a molecule or molecular system coupled in a specific way to the left and right molecular wires.
For the efficient calculation and analytical description of the transmission probability, the Green's function method proves to be particularly useful, as it enables the development of reliable computational schemes.
In the work by Caroli et al. \cite{Caroli}, it was proposed that the tunneling current in metal-insulator-metal heterostructures be described using the formalism of Green's functions. Subsequently, this approach was reformulated and applied to various physical problems, in particular, to the study of the quantum conductance of molecular 
wires \cite{S-G,Fuku,YaG,GV,Davison,Conn}.
 
 Within the framework of the Green's function formalism, the quantity $T(E)$ can be expressed in terms of Green's functions corresponding to the non-interacting left and right wires and the scattering region. 
The  Hamiltonian for the ``left wire-molecular contact-right wire''  system, shown  in Fig.~\ref{Fig1},
takes the form  
\begin{equation} 
\hat H = 
\hat H^{\rm L}+\hat H^{\rm cont}+\hat H^{\rm R}+\hat H^{\rm int},
\end{equation}
where
the Hamiltonian operators $\hat H^{\rm L}$, $\hat H^{\rm R}$, and $\hat H^{\rm cont}$ correspond to the left and right wire and the contact, respectively, and $\hat H^{\rm int}$ is the interaction operator. 
As shown  in Fig.~\ref{Fig1}, we consider a simplified mode of the interaction between a molecule and a wire, which involves  two and four binding atoms from the total number of atoms in the molecule for the PN and PP, respectively.

The procedure for deriving the transmission coefficient by solving the Lippmann-Schwinger equation with a Hamiltonian $\hat H$ is well known \cite{Mujica,Datta,Conn,Chap}. The expression for $T(E)$ involves the Green's functions of the left and right wires, calculated for the binding atoms. These Green's functions are defined via the standard operator equation
\begin{equation} 
{\mathbf G}  =\left[E{\mathbf I}-\hat H^{\rm L, R} \right]^{-1},
\end{equation}
where the electron energy $E$ is expressed in units of $\beta$. For the matrix elements of the Green's functions, we use the notation $\langle n\alpha |G|n'\alpha'\rangle \equiv G_{n,\alpha;n',\alpha'}$, where $|n\alpha\rangle$ corresponds to the $2p_z$ orbital on the $\alpha$-th carbon atom, as shown in Fig.~\ref{Fig1}.   The explicit form of the equations for finding  Green's functions, as well as their solution, are presented in the next section.

\section{Green's functions  for semi-infinite polynaphtalene and polypyrene}\label{GF}

\subsection{Semi-infinite polynaphtalene}\label{GF.1}

Green's functions for  semi-infinite polynaphtalene $G^{\rm PN}_{n,\alpha;n',\alpha'l}$ with  $\alpha'=l$ satisfy the following set of equations:
\begin{equation}\label{a1}
E G^{\rm PN}_{n,l;n',l}  =\delta_{n, n'}- G^{\rm PN}_{n, \lambda_1;n',l} -G^{\rm PN}_{n,\lambda_2;n',l}
- G^{\rm PN}_{(n-1), r;n',l}(1-\delta_{n,1})
\end{equation}
\begin{equation}\label{a2}
E G^{\rm PN}_{n, \lambda_\sigma;n',l}  =-G^{\rm PN}_{n,\rho_\sigma;n',l}-
G^{\rm PN}_{n,l;n',l},
\end{equation}
\begin{equation}\label{a3}
E G^{\rm PN}_{n,\rho_\sigma;n',l}  = -G^{\rm PN}_{n,\lambda_\sigma;n',l}-G^{\rm PN}_{n,\omega_1;n',l} - G^{\rm PN}_{n,\omega_2;n',l}
(1-\delta_{\sigma,1}),
\end{equation}
\begin{equation}\label{a4}
E G^{\rm PN}_{n,\omega_\sigma;n',l}  =-
G^{\rm PN}_{n,\varepsilon_\sigma;n',l} -G^{\rm PN}_{n,\rho_1;n',l} -G^{\rm PN}_{n, \rho_2;n',l}(1-\delta_{\sigma,2}),
\end{equation}
\begin{equation}\label{a5}
E G^{\rm PN}_{n,\varepsilon_\sigma;n',l}  =-G^{\rm PN}_{n,\omega_\sigma;n',l}-
G^{\rm PN}_{n,r;n',l},
\end{equation}
\begin{equation}\label{a6}
E G^{\rm PN}_{n,r;n',l}  =- G^{\rm PN}_{n,\varepsilon_2;n',l}- G^{\rm PN}_{n, \varepsilon_1;n',l}
- G^{\rm PN}_{(n+1),l;n',l},
\end{equation}
where $\sigma=1,2$.

To find the desired Green function $G^{\rm PN}_{1,l;n',l}$ we use the method of  generating functions.
We define the generating functions as follows:
$$
F_\alpha\equiv \sum_{n=1}^{\infty}y^n G^{\rm PN}_{n,\alpha;n',l} , \quad y=e^{i\kappa},
$$
and, after some algebra,  derive the following system for  the generating functions $F_l, F_{\omega_1}$, and $F_r$:
$$
E F_l     +(E^2-3)F_{\omega_1}    +F_r(y-1)-F_{\omega_{2}} =y^{n'},
$$
\begin{equation}\label{a7}
 2EF_l+(E^4-4E^2+1)F_{\omega_1}  -(E^2-1)   F_r -E^2 F_{\omega_2}=0,
\end{equation}
$$
\dfrac 1y E F_l -   F_{\omega_1} +(E^2-2) F_r   -  F_{\omega_2}= EG^{\rm PN}_{1,l;n',l},
$$
where the function $F_{\omega_2}$ can be excluded from system (\ref{a1})-(\ref{a6}) as follows:
$$
 F_{\omega_2}=\dfrac{F_r(E^2-1)+E^2F_{\omega_1}-EF_l}{(E^2-1)^2-E^2}.
$$
Solving system (\ref{a7}), we obtain 
$$
F_l=\dfrac{-y^{n'}E(E^2-2) f_3(E)
+G^{\rm PN}_{1,l;n',l}\Big[f_1(E)+y  f_4(E) \Big]}{\Big( y+\dfrac1y \Big)f_1(E)-
f_2(E) },
$$
where  the following functions on energy are introduced:
$$ 
f_1\equiv 3E^4-7E^2+3,
$$
$$
f_2\equiv E^{10}-12E^8+48E^6-78E^4+50E^2-10,
$$
$$
f_3\equiv E^6-7E^4+11E^2-4,
$$
$$
f_4\equiv E^8-7E^6+13E^4-7E^2+1.
$$
Thus, the dispersion relation for polynaphthalene  is written as follows: 
$$
2\cos\kappa = \dfrac{E^{10}-12E^8+48E^6-78E^4+50E^2-10}{3E^4-7E^2+3}
$$
in agreement with the result obtained in  \cite{CPL}.
Taking into account the analyticity of the generating function for $y$ satisfying 
 $y+1/y=f_2(E)/f_1(E)$, we find the desired Green function in the form
$$
G^{\rm PN}_{1,l;n',l}=\dfrac{-y^{n'}E(E^2-2) (E^6-7E^4+11E^2-4)}{(3E^4-7E^2+3)+y  (E^8-7E^6+13E^4-7E^2+1)}.
$$

It is instructive to compare the presented results with the well-known Green functions for a tight-binding atomic chain presented in Appendix \ref{C}.

\subsection{Semi-infinite polypyrene}\label{GF.2}

Green's functions for semi-infinite sequence of pyrene molecules with  $\alpha'=l_1$ satisfy the following system of equations
($\sigma=1,2$):
\begin{equation}\label{b1}
E G^{\rm PP}_{n,l_\sigma;n',l_1}  =\delta_{\sigma,1}\delta_{n, n'}- G^{\rm PP}_{n,\lambda\sigma;n',l_1} -G^{\rm PP}_{n,\lambda_{\sigma+1};n',l_1}
- G^{\rm PP}_{(n-1),r_\sigma;n',l_1}(1-\delta_{n,1})
\end{equation}
\begin{equation}\label{b2}
E G^{\rm PP}_{n,\lambda_\sigma;n',l_1}  =-G^{\rm PP}_{n,\rho_\sigma;n',l_1}-
G^{\rm PP}_{n,l_\sigma;n',l_1} - G^{\rm PP}_{n,l_{\sigma-1};n',l_1}(1-\delta_{\sigma,1}),
\end{equation}
\begin{equation}\label{b3}
E G^{\rm PP}_{n,\rho_\sigma;n',l_1}  = -G^{\rm PP}_{n,\lambda_\sigma;n',l_1}-G^{\rm PP}_{n, \omega_\sigma;n',l_1} - G^{\rm PP}_{n, \omega_{\sigma-1};n',l_1}(1-\delta_{\sigma,1}),
\end{equation}
\begin{equation}\label{b4}
E G^{\rm PP}_{n,\omega_{\sigma};n',l_1}  =-
G^{\rm PP}_{n,\varepsilon_{\sigma};n',l_1} -G^{\rm PP}_{n,\rho_\sigma;n',l_1} -G^{\rm PP}_{n,\rho_{\sigma+1};n',l_1},
\end{equation}
\begin{equation}\label{b5}
E G^{\rm PP}_{n,\varepsilon_{\sigma};n',l_1}  =-G^{\rm PP}_{n,\omega_{\sigma};n',l_1}-
G^{\rm PP}_{n,r_{\sigma};n',l_1} - G^{\rm PP}_{n,r_{\sigma-1}; n',l}(1-\delta_{\sigma,1}),
\end{equation}
\begin{equation}\label{b6}
E G^{\rm PP}_{n,r_{\sigma};n',l_1}  =- G^{\rm PP}_{n,\varepsilon_{\sigma+1};n',l_1}- G^{\rm PP}_{n,\varepsilon_{\sigma};n',l_1}
- G^{\rm PP}_{(n+1),l_{\sigma};n',l_1},
\end{equation}
\begin{equation}\label{b7}
E G^{\rm PP}_{n,\omega_3;n'm'l}  =-
G^{\rm PP}_{n,\varepsilon_3;n'm'l}  -G^{\rm PP}_{n,\rho_3;n'm'l},
\end{equation}
\begin{equation}\label{b8}
E G^{\rm PP}_{n,\varepsilon_3;n'm'l}  =-G^{\rm PP}_{n,\omega_3;n'm'l}  -G^{\rm PP}_{n,r_2;n'm'l},
\end{equation}
\begin{equation}\label{b9}
E G^{\rm PP}_{n,\lambda_3;n'm'l}  =-G^{\rm PP}_{n,\rho_3;n'm'l}-
G^{\rm PP}_{n,l_2;n'm'l},
\end{equation}
\begin{equation}\label{b10}
E G^{\rm PP}_{n,\rho_3;n'm'l}  =-G^{\rm PP}_{n,\lambda_3;n'm'l}-G^{\rm PP}_{n, \omega_3;n'm'l}.
\end{equation}

As in section \ref{GF.1}, we introduce the  generating functions:
$$
F_\alpha  \equiv \sum_{n=1}^{\infty}y^n G^{\rm PP}_{n,\alpha;n',l_1} , 
\quad y=e^{i\kappa}.
$$
Then system (\ref{b1})--(\ref{b10}) can be rewritten for $\sigma=1,2$:
\begin{equation}\label{b11}
E F_{l_\sigma}  =y\delta_{\sigma,1}- F_{\lambda_\sigma} -F_{\lambda_{\sigma+1}} -yr_\sigma,
\end{equation}
\begin{equation}\label{b12}
E F_{\lambda_\sigma}  =-F_{\rho_\sigma}-
F_{l_{\sigma}} - F_{l_{\sigma-1}}(1-\delta_{\sigma,1}),
\end{equation}
\begin{equation}\label{b13}
E F_{\rho_\sigma}  = -
F_{\lambda_\sigma}-F_{\omega_\sigma} - F_{\omega_{\sigma-1}}(1-\delta_{\sigma,1}),
\end{equation}
\begin{equation}\label{b14}
E F_{\omega_\sigma } =-
F_{\varepsilon_\sigma} -F_{\rho_\sigma} -F_{ \rho_{\sigma+1}},
\end{equation}
\begin{equation}\label{b15}
E F_{\varepsilon_\sigma}   =  -F_{\omega_\sigma}-
F_{r_{\sigma}} - F_{r_{\sigma-1}} (1-\delta_{\sigma,12}),
\end{equation}
\begin{equation}\label{b16}
E F_{r_{\sigma} } =-F_{ \varepsilon_\sigma}- F_{\varepsilon_{\sigma+1}}-\dfrac{1}{ y} 
\big(F_{l_{\sigma}}-y G^{\rm PP}_{1, l_\sigma;n',l_1}\big),
\end{equation}
\begin{equation}\label{b17}
EF_{\omega_3}+F_{\varepsilon_3}+F_{\rho_3}= EF_{\varepsilon_3}+F_{\omega_3}+F_{r_2}=
EF_{\lambda_{3}}+F_{\rho_{3}}+F_{l_2}=
EF_{\rho_3}+F_{\lambda_3}+\omega_{3}=0.
\end{equation}

The determinant of system (\ref{b11})-(\ref{b17}) was found with the help of MATLAB software
 $$
{\mathcal D}= \Big( \frac{1}{y^2}+y^2+2\Big )\big ( 6E^4-13E^2+6 \big )
$$
$$
-2\Big( \frac{1}{y}+y\Big )\big(3E^{10}-29E^8+99E^6-146E^4+93E^2-21\big)
+E^{16}-21E^{14}+174E^{12}-738E^{10} 
$$
\begin{equation}\label{a18}
+1735E^8-2289E^6+1626E^4-548E^2+61\equiv A \Big( \frac{1}{y}+y \Big)^2-2B\Big( \frac{1}{y}+y \Big)+C.
\end{equation}
Note that the dispersion relation ${\mathcal D}=0$, where $ {\mathcal D}$ is given by expression (\ref{a18}), was recently reported and analyzed in Ref.\cite{Arx}.
The generating function $F_{l_1}$, which satisfies system  (\ref{b11})-(\ref{b17}), has the form
$$
F_{l_1}=\dfrac{Ey\Big [ \Big(y+\dfrac1y  \Big)P_{1}+P_{2}\Big]
+G^{\rm PP}_{1, l_1;n',l_1}\Big (  y^2P_{3}+yP_{4}+P_{5}+\dfrac1y A\Big)
+G^{\rm PP}_{1, l_2;n',l_1}\big (y^2 P_{6}+yP_{7} +P_{8} \big )}{A\Big( \dfrac{1}{y^2}+y^2+2\Big )-2
B\Big( \dfrac{1}{y}+y\Big )+C},
$$
where the following energy dependent combinations are introduced:
$$
P_{1}=-3E^8+23E^6-58E^4+58E^2-19,
$$
$$
P_{2}=E^{14}-18E^{12}+125E^{10}-431E^8+790E^6-762E^4+352E^2-59,
$$
$$
P_{3}=3E^8-18E^6+31E^4-18E^2+3,
$$
$$ 
P_{4}=-(E^{14}-16E^{12}+97E^{10}-284E^8+427E^6-331E^4+126E^2-19),
$$
$$
P_{5}=-(3E^{10}-32E^8+117E^6-177E^4+111E^2-24),
$$
$$
P_{6}=-(E^2-1)^4,
$$
$$
P_{7}=-2E^{12}+24E^{10}-106E^8+214E^6-200E^4+74E^2-6,
$$
$$
P_{8}=-3E^{10}+23E^8-56E^6+49E^4-6E^2-6.
$$
Then, using $y_{1,2}$ satisfying relation ${\mathcal D}=0$:
\begin{equation}\label{a19}
\dfrac{1}{y_{1,2}}+y_{1,2}=\dfrac{B\pm\sqrt{B^2-AC}}{A}\equiv 2\cos\kappa_{1,2},
\end{equation}
we finally obtain the desired expressions for the Green functions:
$$
G_{1, l_1;1,l_1}=E
 \dfrac{-y_1\Big ( 2\cos \kappa_1 P_{1}+P_{2}\Big)\big (y_2^2 P_{6}+y_2P_{7} +P_{8} \big )+\{ y_1\leftrightarrow y_2 \} }
{\Big (  y_1^2P_{3}+y_1P_{4}+P_{5}+\dfrac{1}{y_1} A\Big)\big (y_2^2 P_{6}+y_2P_{7} +P_{8} \big ) - \{ y_1\leftrightarrow y_2 \}},
$$
$$
G_{1, l_2;1,l_1}=E
 \dfrac{-y_2\Big ( 2\cos \kappa_2 P_{1}+P_{2}\Big)\Big (  y_1^2P_{3}+y_1P_{4}+P_{5}+\dfrac{1}{y_1} A\Big)+\{ y_1\leftrightarrow y_2 \} }
{\Big (  y_1^2P_{3}+y_1P_{4}+P_{5}+\dfrac{1}{y_1} A\Big)\big (y_2^2 P_{6}+y_2P_{7} +P_{8} \big ) - \{ y_1\leftrightarrow y_2 \}}.
$$

\section{Conclusions}
In summary, within the tight-binding approximation, exact analytical expressions have been derived for the Green's functions of semi-infinite and infinite naphthalene and pyrene oligomers. The obtained expression can be used  to determine transmission coefficients in structures of the "molecular wire - molecule (or molecular system) -molecular wire" type, where polynaphthalene and polypyrene serve as the molecular wires.

\appendix

\section{ Infinite polynaphtalene }\label{A}

The only difference from the system (\ref{a1})-(\ref{a6}) lies in the first equation, which, for the infinite case, takes the form:
\begin{equation}\label{c1}
E G^{{\rm PN},i}_{n,l;n',l}  =\delta_{n, n'}- G^{{\rm PN},i}_{n, \lambda_1;n',l} -G^{{\rm PN},i}_{n,\lambda_2;n',l}- G^{{\rm PN},i}_{(n-1), r;n',l},
\end{equation}
where the superscript $i$ means "infinite".
To solve the system we introduce the functions $g_\alpha$ as follows:
\begin{equation}\label{c2}
G^{{\rm PN},i}_{n,\alpha;n',l}=\dfrac{1}{2\pi}\int\limits_0^{2\pi}e^{i\kappa(n-n')}g_\alpha(E,\kappa)d\kappa, \qquad \gamma\equiv e^{i\kappa}.
\end{equation}
Then the counterpart of system (\ref{a7}) can be written in the form:
$$
Eg_l+(E^2-3)g_{\omega_1}+g_r\Big( \dfrac1\gamma-1\Big) -g_{\omega_2}=1
$$
$$
 2Eg_l+(E^4-4E^2+1) g_{\omega_1}  -(E^2-1)   g_r -E^2 g_{\omega_2}=0,
$$
$$
\gamma E g_l-   g_{\omega_1} +(E^2-2) g_r  -g_{\omega_2}  =0
$$
with
$$
 g_{\omega_2}=\dfrac{g_r(E^2-1)+E^2g_{\omega_1}-Eg_l}{(E^2-1)^2-E^2}.
$$
Substituting the obtained solutions in Eq.(\ref{c2}) and performing integration, we obtain the complete set of expressions for the Green's functions $G^{{\rm PN},i}_{n,\alpha;n',l}$:
\begin{equation}
G^{{\rm PN},i}_{n,l;n',l}=-\dfrac{E(E^2-2) (E^6-7E^4+11E^2-4)}{3E^4-7E^2+3}\dfrac{e^{ik|n-n'|}}{2i\sin k},
\end{equation}
\begin{equation}
G^{{\rm PN},i}_{n,r;n',l}= \dfrac{e^{ik|n-n'|}}{2i\sin k}+ \dfrac{E^8-7E^6+13E^4-7E^2+1}{3E^4-7E^2+3} \cdot\dfrac{e^{ik|n-n'+1|}}{2i\sin k},
\end{equation}
\begin{equation}
G^{{\rm PN},i}_{n,\omega_1;n',l}=\dfrac{ (2E^2-3)(E^4-3E^2+1)}{3E^4-7E^2+3} \cdot \dfrac{e^{ik|n-n'|}}{2i\sin k}+ \dfrac{(E^2-1)^3}{3E^4-7E^2+3}  
 \cdot \dfrac{e^{ik|n-n'+1|}}{2i\sin k},
\end{equation}
\begin{equation}
G^{{\rm PN},i}_{n,\lambda_1;n',l}=
\dfrac{(E^2-1) \big (E^6-7E^4+13E^2 -6 \big)}{3E^4-7E^2+3} \cdot  \dfrac{e^{ik|n-n'|}}{2i\sin k}+ \dfrac{(E^2-2)(2E^2-1)}{3E^4-7E^2+3}  \cdot \dfrac{e^{ik|n-n'+1|}}{2i\sin k},
\end{equation}
\begin{equation}
G^{{\rm PN},i}_{n,\lambda_2;n',l}=\dfrac{E^8-8E^6+19E^4-16E^2 +3}{3E^4-7E^2+3} \cdot \dfrac{e^{ik|n-n'|}}{2i\sin k}+ \dfrac{(E^2-1)^2}{3E^4-7E^2+3}  
 \cdot \dfrac{e^{ik|n-n'+1|}}{2i\sin k},
\end{equation}
where
$$
2\cos k = \dfrac{E^{10}-12E^8+48E^6-78E^4+50E^2-10}{3E^4-7E^2+3}.
$$
The correctness of  the obtained expressions can be checked by direct substitution.

\section{Infinite polypyrene}\label{B}
For infinite polypyrene the first two equations of system (\ref{b1})-(\ref{b10}) are
\begin{equation}\label{d1}
E G^{{\rm PP},i}_{n,l_\sigma;n',l_1}  =\delta_{\sigma,1}\delta_{n, n'}- G^{{\rm PP},i}_{n,\lambda\sigma;n',l_1} -G^{{\rm PP},i}_{n,\lambda_{\sigma+1};n',l_1}
- G^{{\rm PP},i}_{(n-1),r_\sigma;n',l_1}, \quad \sigma=1,2.
\end{equation}
Introducing the functions $g_\alpha$ in the form (\ref{c2}) and solving the obtained system of equations, we find
$$
g_{l_1} { D}=E\Big[ \Big(\gamma+\dfrac1\gamma\Big ) P_{1}+P_{2}\Big ],
$$
$$
g_{l_2} { D}=E\Big (   \gamma P_{9}+\dfrac{P_{10}}{\gamma}+P_{11}\Big),
$$
where
$$
D=A \Big( \frac{1}{\gamma}+\gamma \Big)^2-2B\Big( \frac{1}{\gamma}+\gamma \Big)+C,
$$
$$
P_9=E^{12}-13E^{10}+64E^8-154E^6+198E^4-131E^2+34,
$$
$$
P_{10}=3E^8-20E^6+42E^4-34E^2+9,
$$
$$     
P_{11}=E^8-3E^6-3E^4+12E^2-6.
$$
Performing integration, we finally obtain
$$
G^{{\rm PP},i}_{1,l_1;1,l_1}=\dfrac{E}{2\sqrt{B^2-AC}}\Bigg(\dfrac{2\cos k_1q_{11}+q_{12}}{2i\sin k_1}
-\dfrac{2\cos k_2q_{11}+q_{12}}{2i\sin k_2}   \Bigg ).
$$
and
$$
 G^{{\rm PP},i}_{1,l_2;1,l_1} =\dfrac{E}{2\sqrt{B^2-AC}}\Bigg[\dfrac{2\cos k_1\big( P_{43} +P_{42}\big )/2+P_{41}}{2i\sin k_1}
-\dfrac{2\cos k_2\big( P_{43} +P_{42}\big )/2+P_{41}}{2i\sin k_2}   \Bigg ],
$$
where
$$
2\cos k_{1,2}=\dfrac{B\pm\sqrt{B^2-AC}}{A}.
$$

\section{Green's functions for infinite and semi-infinite atomic chains}\label{C}
\subsection{Infinite atomic chain}

The following equation describes the Green function $G_{n,n'}$
for infinite atomic chain:
\begin{equation}\label{1}
E G_{n,n'}  =\delta_{n, n'} -G_{(n+1),n'}- G_{(n-1),n'}.
\end{equation}
Introducing the function
$$
G_{n,n'}=\dfrac{1}{2\pi}\int\limits_0^{2\pi}e^{i\kappa(n-n')}g(E,\kappa)d\kappa, \qquad \gamma\equiv e^{i\kappa},
$$
we get from (\ref{1}):
$$
Eg(E,\kappa)+\gamma g(E,\kappa)+\dfrac1\gamma g(E,\kappa)=1, \qquad g(E,\kappa)
=\dfrac{1}{E+\gamma+1/\gamma}=\dfrac{1}{E+2\cos\kappa}.
$$
Performing integration, we obtain
\begin{equation}
G_{n,n'}=\dfrac{1}{\sqrt{E^2-4}}\Big ( \dfrac{\sqrt{E^2-4}-E}{2} \Big )^{|n-n'|},
\end{equation}
or,
 using notation $E=-2\cos k$, 
 $$
G_{n,n'}=\dfrac{e^{|n-n'|\,k}}{2i\sin k}.
$$

\subsection{Semi-infinite atomic chain}
We now ave instead of (\ref{1}):
\begin{equation}\label{2}
E G_{n,n'}  =\delta_{n, n'} -G_{(n+1),n'}- G_{(n-1),n'}(1-\delta_{n,1}).
\end{equation}
Introducing the generating function
$$
g_{n'}\equiv \sum_{n=1}^{\infty}y^n G_{n,n'} , \quad y=e^{i\kappa},
$$
we find
$$
Eg_{n'}=y^{n'}-\dfrac 1y \big(g-y G_{1,n'}\big)-yg,
 \qquad g_{n'}=\dfrac{y^{n'}+G_{1,n'}}{E+y+1/y}=\dfrac{y^{n'}+G_{1,n'}}{E+2\cos\kappa}.
$$
Using the analyticity of $g_{n'}$, we get for $E=-2\cos\kappa$
$$
G_{1,n'}=-e^{i\kappa n'}.
$$
This result is consistent with the known expression  for semi-infinite atomic chain
 found in \cite{Datta}
$$
G_{n,n'} =\left \{\begin{matrix}
-e^{i\kappa n}\dfrac{\sin \kappa n'}{\sin \kappa},& \text{if} \quad n\geq n'\\[7pt]
n \leftrightarrow n', & \text{if} \quad n<n'.
\end{matrix}
\right .
$$

\end{document}